\documentclass{webofc-arxiv}
\usepackage[varg]{txfonts}
\usepackage{amsmath}
\usepackage{graphicx}
\usepackage{booktabs}
\usepackage{hyperref}
\usepackage{url}
\hypersetup{colorlinks=true,citecolor=blue,urlcolor=blue,linkcolor=blue}
\graphicspath{{figures/}}

\makeatletter
\renewcommand{\bibfont}{\@BibliographyFont\raggedright}
\makeatother
\makeatletter
\renewcommand\@makecaption[2]{%
  \par\addvspace\abovecaptionskip
  \begingroup
    \leftskip\z@skip \rightskip\z@skip \parindent\z@
    \parfillskip\@flushglue
    \@CaptionFont{\@CaptionTitleFont #1\@FloatCounterEnd\@FloatCounterSep}%
    \ignorespaces#2\par
  \endgroup
  \par\addvspace\belowcaptionskip}
\renewcommand\@makesidecaption[2]{%
  \raisebox{0.5\@floatheight}{%
    \parbox{\@tempdima}{%
      \@CaptionFont{\@CaptionTitleFont #1\@FloatCounterEnd\@FloatCounterSep}%
      \ignorespaces#2}}}
\makeatother

\newcommand{\BR}{\mathcal{B}}
\newcommand{\Bref}{\mathcal{B}_{\rm ref}}
\newcommand{\Brefi}{\mathcal{B}_{{\rm ref},i}}
\newcommand{\Op}{\mathcal{O}}
\newcommand{\Lag}{\mathcal{L}}
\newcommand{\GeV}{\,\mathrm{GeV}}
\newcommand{\TeV}{\,\mathrm{TeV}}
\newcommand{\abinv}{\,\mathrm{ab}^{-1}}

\begin{document}

\title{Rare top-quark decays at future linear colliders}

\author{\firstname{Adil} \lastname{Jueid}\inst{1}\fnsep\thanks{\email{adiljueid@kias.re.kr}}}

\institute{Center for AI and Natural Sciences, KIAS, 02455 Seoul, Korea}

\abstract{%
Flavour-changing neutral-current decays of the top quark are so strongly
suppressed in the Standard Model that observing any of them at a collider would
be clear evidence of new physics. I discuss rare top decays at future electron--positron linear
colliders within a general-flavour Standard Model Effective Field Theory. The
two-body modes $t\to q\gamma,qZ,qg,qh$, three-body semileptonic and
lepton-flavour-violating decays, and final states with two gauge bosons are
described with a single set of Wilson coefficients. Reference branching
fractions are computed at tree level. Using polarised top-pair production cross sections
for centre-of-mass energies between threshold and 3~TeV, and for
various operating scenarios of the ILC, CLIC and LCF,
I show which decay channels are limited by their rates and which by
their backgrounds. A comparison with a previous CLIC $t\to c\gamma$ analysis
puts these numbers in context.}

\maketitle

\section{Introduction}
\label{sec:intro}
Being the heaviest particle in the Standard Model (SM), the top quark is one of the
natural places to search for new physics beyond the SM that stabilises the electroweak
scale. Its flavour-changing neutral-current (FCNC) transitions are a particularly
clean target for that purpose. In the SM, they are absent at tree level and
strongly suppressed at one loop by the Glashow--Iliopoulos--Maiani (GIM)
mechanism, as shown explicitly in the early calculations of refs.~\cite{Eilam:1990zc,Mele:1998ag}. With updated
SM input parameters, one
finds $\BR(t\to c\gamma)\sim5\times10^{-14}$, $\BR(t\to cZ)\sim10^{-14}$,
$\BR(t\to cg)\sim5\times10^{-12}$ and $\BR(t\to ch)\sim10^{-15}$, with the
corresponding $t\to u$ rates smaller still~\cite{Aguilar-Saavedra:2004mfd}.
Any observable signal would therefore be an unambiguous sign of new physics.

Many extensions of the SM lift these rates to observable levels, as shown in
studies of extended Higgs
sectors~\cite{Atwood:1996vj,Bejar:2000ub,Chen:2013qta,Banerjee:2018fsx,Altmannshofer:2019ogm,Herrero-Garcia:2019mcy,Hou:2020chc,Cai:2022xha,Hou:2026xap,Ma:2026dxn,Coleppa:2026fdj},
vector-like quarks~\cite{Aguilar-Saavedra:2002phh}, warped extra dimensions
and composite Higgs models~\cite{Agashe:2006wa,Azatov:2014lha,Airen:2026szh},
supersymmetric
models~\cite{Yang:1997dk,Guasch:1999jp,Cao:2007dk,Dedes:2014asa,Sun:2023zeb},
left--right symmetric models~\cite{Frank:2023fkc}, little Higgs
models~\cite{Hong-Sheng:2007acy,Yang:2013lpa}, flavour-changing $Z'$
models~\cite{Arhrib:2006sg}, leptoquark models~\cite{Kim:2018oih,Chala:2018agk}
and dark-matter models~\cite{Liu:2021crr,Jueid:2024cge,Bhattacharya:2025mlg}.

On the experimental side, LHC searches, most of them using the full Run~2
dataset, have pushed the limits down to $\BR(t\to u\gamma)<0.85\times10^{-5}$ and
$\BR(t\to c\gamma)<1.5\times10^{-5}$~\cite{ATLAS:2022per,CMS:2023bjm},
$\BR(t\to uZ)<6.2\times10^{-5}$ and $\BR(t\to cZ)<1.3\times10^{-4}$~\cite{ATLAS:2023qzr},
$\BR(t\to ug)<2.0\times10^{-5}$ and $\BR(t\to cg)<3.7\times10^{-4}$~\cite{CMS:2016uzc,ATLAS:2021amo},
and $\BR(t\to qh)$ of a few $\times10^{-4}$~\cite{ATLAS:2024mih,CMS:2024ubt}.
Searches for charged-lepton flavour violation (CLFV) are even more constraining, with
$\BR(t\to e\mu u)<(1.2$--$3.2)\times10^{-8}$ depending on the Lorentz
structure~\cite{CMS:2023iul}, and CMS has recently presented a global
effective-field-theory interpretation of multilepton final states~\cite{CMS:2026gys}.
Since such limits depend on the assumed operators, they are best combined in
a gauge-invariant framework~\cite{Durieux:2014xla,Kala:2026xzo}.

The next steps have been the subject of many phenomenological studies. At the
high-luminosity LHC (HL-LHC) and future hadron colliders, the expected sensitivities range from
$10^{-4}$ down to $10^{-6}$~\cite{Azzi:2019yne,Liu:2020bem,Cremer:2023gne,Schwienhorst:2022yqu},
and modern machine-learning methods, such as those based on graph neural networks and transformers,
can substantially improve on both cut-based and
traditional machine-learning analyses~\cite{Fuks:2025qgh,Fuks:2026onk,De:2026ozc}. Electron--proton
collisions offer complementary access to the $tqZ$
vertex~\cite{Behera:2018ryv}. Lepton colliders are well suited to these
searches because of their clean environment~\cite{BarShalom,Khanpour:2014xla,Melic:2016lxl,CLICdp:2018esa,Shi:2019epw,Sarkar:2026wma,Yang:2026dzr}.
Muon colliders
would extend the reach further, in particular for four-fermion
operators~\cite{Ake:2023xcz,Senol:2026ujg}.

In this contribution, I discuss the prospects for rare top decays at the
proposed linear colliders, from the International Linear Collider (ILC) and Compact Linear Collider (CLIC) stages
to the Linear Collider
Facility (LCF)~\cite{LinearColliderVision:2025hlt}. The emphasis is on three classes of decays that are often
treated separately, namely two-body,
semileptonic three-body and two-gauge-boson decays, which are described here within a
common effective field theory (EFT). A more detailed
account will be given in a forthcoming publication. The rest of
this contribution is organised as follows. In section~\ref{sec:eft}, I present the
EFT description of the rare top-quark decays. The reference
branching fractions are discussed in section~\ref{sec:decays}. In
section~\ref{sec:production}, I discuss the sensitivity of
linear colliders to these rare decays using simple cut-and-count methods
and assuming fixed signal efficiencies.

\section{Effective field theory description}
\label{sec:eft}
\begin{figure}[t]
  \centering
  \includegraphics[width=0.86\textwidth]{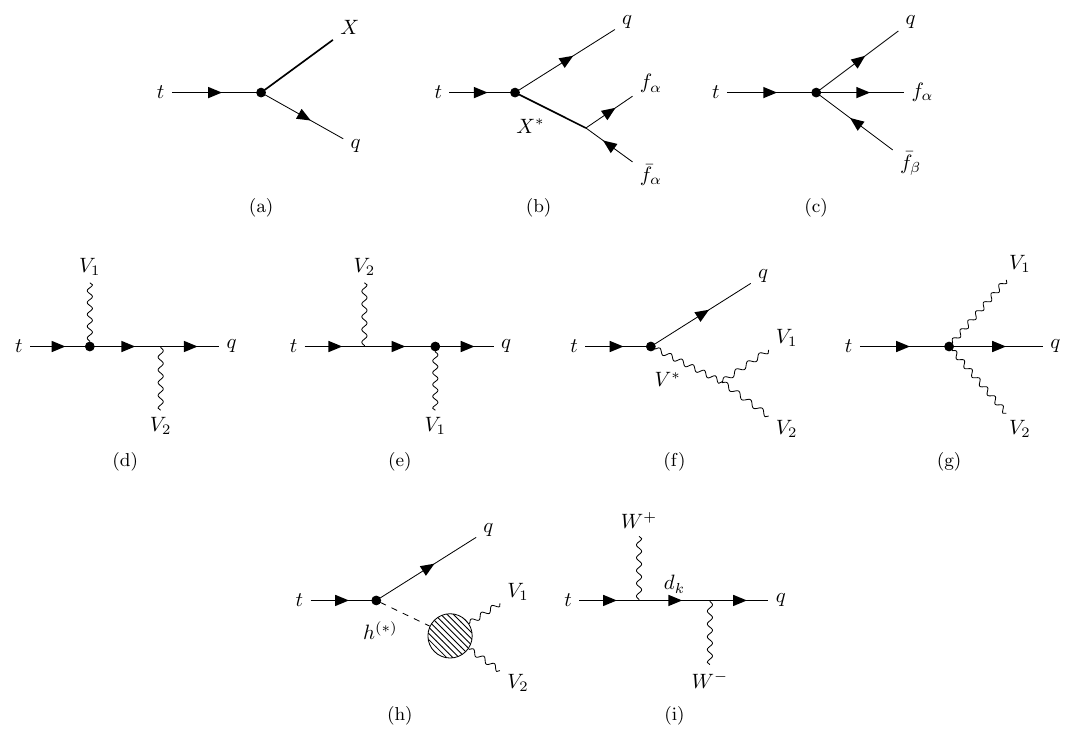}
  \caption{Generic topologies for the rare decays discussed in this article. A
    filled dot denotes a single dimension-six insertion. (a) Two-body decays $t\to qX$ with
    $X=\gamma,Z,g,h$. (b) Three-body decays $t\to qf\bar f$ through an
    off-shell $X=\gamma,Z,h$ and (c) through a semileptonic contact
    interaction, with $f=\ell,\nu$; for $\alpha\neq\beta$ the latter gives the
    CLFV modes. (d)--(g) Two gauge bosons, $V_{1,2}=\gamma,Z,W,g$: radiation off the light quark (d) or the top quark (e),
    emission through a triple-gauge vertex (f), and the gauge-related contact
    terms of $\Op_{uG}$ and $\Op_{uW}$ for $gg$ and $W^+W^-$ (g). (h) Resonant or off-shell Higgs boson,
    where the blob stands for the loop-induced $h\to\gamma\gamma,Z\gamma,gg$ or
    the tree-level $hW^+W^-$ coupling. (i) Charged-current contribution to
    $t\to qW^+W^-$ with an internal down-type quark, present in the SM and
    modified by the EFT. Charge-conjugate final states are implied.}
  \label{fig:diagrams}
\end{figure}

Assuming that the new states are heavy, I write the Lagrangian as
\begin{equation}
  \Lag=\Lag_{\rm SM}+\sum_i\frac{C_i}{\Lambda^2}\Op_i^{(6)}+\dots,
  \label{eq:lag}
\end{equation}
in the Warsaw basis~\cite{Warsaw} with general flavour structure and
conserved baryon and lepton numbers. The operators that change the flavour of an
up-type quark at tree level and are relevant to the decays considered here are
\begin{equation}
  \begin{aligned}
    \Op_{uB}^{ij}&=(\bar Q_i\sigma^{\mu\nu}u_j)\tilde\varphi B_{\mu\nu}, &
    \Op_{uW}^{ij}&=(\bar Q_i\sigma^{\mu\nu}\tau^I u_j)\tilde\varphi W^I_{\mu\nu},\\
    \Op_{uG}^{ij}&=(\bar Q_i\sigma^{\mu\nu}T^A u_j)\tilde\varphi G^A_{\mu\nu}, &
    \Op_{u\varphi}^{ij}&=(\varphi^\dagger\varphi)(\bar Q_iu_j\tilde\varphi),\\
    \Op_{\varphi Q}^{(1)ij}&=(\varphi^\dagger i\overleftrightarrow{D}_{\!\mu}\varphi)(\bar Q_i\gamma^\mu Q_j), &
    \Op_{\varphi Q}^{(3)ij}&=(\varphi^\dagger i\overleftrightarrow{D}{}^I_{\!\mu}\varphi)(\bar Q_i\tau^I\gamma^\mu Q_j),\\
    \Op_{\varphi u}^{ij}&=(\varphi^\dagger i\overleftrightarrow{D}_{\!\mu}\varphi)(\bar u_i\gamma^\mu u_j), &
    \Op_{\ell u}^{\alpha\beta ij}&=(\bar L_\alpha\gamma_\mu L_\beta)(\bar u_i\gamma^\mu u_j),\\
    \Op_{\ell Q}^{(1)\alpha\beta ij}&=(\bar L_\alpha\gamma_\mu L_\beta)(\bar Q_i\gamma^\mu Q_j), &
    \Op_{\ell Q}^{(3)\alpha\beta ij}&=(\bar L_\alpha\gamma_\mu\tau^I L_\beta)(\bar Q_i\gamma^\mu\tau^I Q_j),\\
    \Op_{eQ}^{\alpha\beta ij}&=(\bar e_\alpha\gamma_\mu e_\beta)(\bar Q_i\gamma^\mu Q_j), &
    \Op_{eu}^{\alpha\beta ij}&=(\bar e_\alpha\gamma_\mu e_\beta)(\bar u_i\gamma^\mu u_j),\\
    \Op_{\ell equ}^{(1)\alpha\beta ij}&=(\bar L_\alpha^r e_\beta)\,\epsilon_{rs}\,(\bar Q_i^s u_j), &
    \Op_{\ell equ}^{(3)\alpha\beta ij}&=(\bar L_\alpha^r\sigma_{\mu\nu}e_\beta)\,\epsilon_{rs}\,(\bar Q_i^s\sigma^{\mu\nu}u_j),
  \end{aligned}
  \label{eq:operators}
\end{equation}
where the Hermitian conjugates of the non-Hermitian operators are implied.
Here $Q$ and $L$ are the left-handed quark and lepton doublets, $u$ and $e$ the
right-handed singlets, $\varphi$ the Higgs doublet with
$\tilde\varphi=i\tau^2\varphi^*$, $\tau^I$ the Pauli matrices, $T^A$ the colour
generators and $\epsilon_{rs}$ the antisymmetric $SU(2)_L$ tensor. In the equation
above, the quark flavour indices are
$ij=a3$ or $3a$, with $a=1,2$ for $q=u,c$. For the dipole, Yukawa-like, scalar
and tensor operators the two orderings correspond to independent chiral
structures, while for the vector operators they are related by Hermitian
conjugation, which also exchanges the lepton indices of the four-fermion operators.
The dipoles $\Op_{uB}$, $\Op_{uW}$ and $\Op_{uG}$ drive the
decays into gauge bosons, the Yukawa-like operator $\Op_{u\varphi}$ gives
$t\to qh$, and the Higgs--quark currents $\Op_{\varphi Q}^{(1,3)}$ and
$\Op_{\varphi u}$ modify the $Z$ couplings. The remaining vector, scalar and
tensor four-fermion operators contribute to final states with charged leptons
or neutrinos, and carry two lepton indices $\alpha\beta$ in addition to
the quark indices. A useful dictionary between these operators,
anomalous couplings and the conventions of public Monte Carlo models is given
in refs.~\cite{Aguilar-Saavedra:2018ksv,Durieux:2014xla}.

The main reason for working with gauge-invariant operators, rather than with
independent $tq\gamma$, $tqZ$ and contact vertices, is that electroweak symmetry
correlates the channels. After symmetry breaking, the neutral dipoles are
\begin{equation}
  C_{u\gamma}=c_W C_{uB}+s_W C_{uW},\qquad
  C_{uZ}=-s_W C_{uB}+c_W C_{uW},
  \label{eq:rotation}
\end{equation}
so a single $C_{uB}$ or $C_{uW}$ produces both $t\to q\gamma$ and $t\to qZ$.
A pure photon dipole requires a tuned combination and still leaves
charged-current effects from $\Op_{uW}$. Similarly, the $Z$ coupling of
left-handed quarks probes $C_{\varphi Q}^{(1)}-C_{\varphi Q}^{(3)}$, while
charged leptons and neutrinos select, respectively, the difference and the sum of
$C_{\ell Q}^{(1)}$ and $C_{\ell Q}^{(3)}$, which ties $t\to q\nu\bar\nu$ to the
charged-lepton modes. For CLFV decays, the two charge
assignments, $qe^-\mu^+$ and $q\mu^-e^+$, come from different coefficients and
must be kept apart~\cite{LFV}. The generic topologies for all the decays
considered here are collected in fig.~\ref{fig:diagrams}.

For massless light quarks, the two flavour orderings $a3$ and $3a$ of the dipole
and Yukawa-like operators produce light quarks of opposite chirality. They
therefore do not interfere and give equal two-body widths
(fig.~\ref{fig:diagrams}a), which scale as $|C|^2/\Lambda^4$. Since the SM amplitude for
these final states is negligible, the leading signal is the square of the
dimension-six amplitude, and higher-order terms in the EFT expansion are
neglected. Dropping the quadratic
term, as is often done in fits to flavour-conserving top observables, would
simply remove the signal. In $t\to q\ell^+\ell^-$, a single dipole
coefficient generates both photon and $Z$ exchange
(fig.~\ref{fig:diagrams}b), so the product $\BR(t\to qZ)\BR(Z\to\ell\ell)$ is
only the pole approximation, and a lower cut on $m_{\ell\ell}$ is needed to
define the photon contribution. The semileptonic operators contribute through
the contact diagram (fig.~\ref{fig:diagrams}c).

Final states with two gauge bosons are generated by the same dimension-six
operators. A dipole or current insertion followed by
radiation off the quark lines (figs.~\ref{fig:diagrams}d,e) yields
$q\gamma\gamma$, $q\gamma g$, $qZ\gamma$ and $qZg$. For $qgg$ and $qW^+W^-$ the
triple-gauge vertices (fig.~\ref{fig:diagrams}f) contribute as well, and the
non-Abelian parts of $\Op_{uG}$ and $\Op_{uW}$ contain $tqgg$ and $tqW^+W^-$
contact vertices whose coefficients are fixed by gauge invariance
(fig.~\ref{fig:diagrams}g). Kinematically, $qZ\gamma$ and $qZg$ have about 80~GeV of
phase space above threshold, $qW^+W^-$ only about 12~GeV, and two on-shell $Z$
bosons are forbidden, as is the fully on-shell $bWZ$ final
state~\cite{Jenkins:1996zd,dEnterria:2023wjq}. The $qW^+W^-$ mode also receives
charged-current contributions with an internal down-type quark
(fig.~\ref{fig:diagrams}i), which are already present in the
SM~\cite{Jenkins:1996zd}. In addition, $q\gamma\gamma$,
$qZ\gamma$ and $qgg$ receive a resonant contribution from $t\to qh$ followed by
a loop-induced Higgs decay (fig.~\ref{fig:diagrams}h), which should be
analysed in a separate mass window.

\section{Decay branching ratios of the top quark}
\label{sec:decays}
The decay widths are computed at tree level with the general-flavour
\textsf{SMEFTsim}~3.0 model~\cite{SMEFTsim}, and matrix elements are calculated
using \textsf{MadGraph5\_aMC@NLO} version 3.5.6~\cite{MG5}, keeping at most
one dimension-six insertion per amplitude and its square.
Next-to-leading-order QCD corrections
are known for the two-body~\cite{Zhang:2008yn,Zhang:2010bm,Drobnak:2010by,Zhang:2013xya,ZhangDecay}
and the three-body semileptonic decays~\cite{ZhangDecay}, but they are not included here. Light quarks
and leptons are massless, the
CKM matrix is set to unity and the couplings are not evolved. One real
coefficient is switched on at a time, with $C_i=1$ and $\Lambda=1\TeV$, and
the branching fraction is normalised to a fixed reference width,
\begin{equation}
  \BR_i(C_i,\Lambda)=\Brefi\,|C_i|^2\left(\frac{1\TeV}{\Lambda}\right)^4,
  \qquad \Brefi=\frac{\Gamma_i}{\Gamma(t\to bW)},
  \label{eq:scaling}
\end{equation}
where $\Gamma(t\to bW)=1.32\GeV$ is the SM width calculated at next-to-next-to-leading order in QCD
and next-to-leading order in electroweak corrections~\cite{Gao:2012ja}.
These are reference normalisations for rescaling, not allowed benchmark points:
unit coefficients at 1~TeV are already excluded for most operators by the LHC
results cited above. Three-body charged-lepton modes are defined with
$m_{\ell\ell}>10\GeV$, and final states with photons or gluons are made
infrared safe by requiring $E_i>10\GeV$ and $m_{ij}>10\GeV$ for all daughters
in the top rest frame.\footnote{These thresholds are part of the definition of
the resolved rates, which grow logarithmically as a photon or gluon becomes soft
or collinear. The choice of 10~GeV is small compared with the average daughter
energy of about 57~GeV. Lowering the energy cut to 5~GeV increases most of these
rates by 30--40\%, while raising it to 20~GeV reduces them by 40--50\%; the
dependence on the $m_{ij}$ cut is of similar size.}

\begin{table}[t]
  \centering
  \small
  \caption{Two-body reference branching fractions for one real coefficient
    $C_i^{a3}$ equal to one at $\Lambda=1$~TeV, normalised to
    $\Gamma_t=1.32$~GeV. Each entry corresponds to either $q=u$ or $q=c$, not
    to their sum. The values scale as $|C_i|^2(1\,\mathrm{TeV}/\Lambda)^4$.}
  \label{tab:twobody}
  \renewcommand{\arraystretch}{1.25}
  \begin{tabular}{llc@{\hspace{2.2em}}llc}
    \toprule
    Mode & Coefficient & $\Bref$ & Mode & Coefficient & $\Bref$\\
    \midrule
    $q\gamma$ & $C_{uB}$       & $7.3\times10^{-3}$ & $qZ$ & $C_{uB}$              & $1.2\times10^{-3}$\\
    $q\gamma$ & $C_{uW}$       & $2.1\times10^{-3}$ & $qZ$ & $C_{uW}$              & $4.3\times10^{-3}$\\
    $qg$      & $C_{uG}$       & $1.3\times10^{-2}$ & $qZ$ & $C_{\varphi Q}^{(1)}$ & $1.9\times10^{-3}$\\
    $qh$      & $C_{u\varphi}$ & $5.4\times10^{-4}$ & $qZ$ & $C_{\varphi u}$       & $1.9\times10^{-3}$\\
    \bottomrule
  \end{tabular}
\end{table}

The two-body results are given in table~\ref{tab:twobody}. The chromodipole
gives the largest rate, $\Bref(t\to qg)=1.3\times10^{-2}$, owing to the colour
factor, the value of $\alpha_s$ and the absence of a mixing angle. A unit $C_{uB}$ gives
$\Bref(t\to q\gamma)=7.3\times10^{-3}$ together with
$\Bref(t\to qZ)=1.2\times10^{-3}$, which illustrates eq.~\eqref{eq:rotation}:
the photon and $Z$ rates are two projections of the same coefficient. The
left- and right-handed currents $C_{\varphi Q}^{(1)}$ and $C_{\varphi u}$ give
identical $qZ$ widths at this order, and $t\to qh$ has the smallest reference
value, $5.4\times10^{-4}$.

\begin{table}[t]
  \centering
  \caption{Selected three-body reference branching fractions for one real
    coefficient equal to one at $\Lambda=1$~TeV. Charged dileptons require
    $m_{\ell\ell}>10$~GeV; the neutrino mode is for a single species; the CLFV
    rows are for the charge assignment $qe^-\mu^+$ only. Modes with photons and
    gluons use the resolution cuts given in the text, while $qW^+W^-$ is
    inclusive with on-shell $W$ bosons.}
  \label{tab:threebody}
  \small
  \renewcommand{\arraystretch}{1.25}
  \begin{tabular}{llc@{\hspace{2.2em}}llc}
    \toprule
    Mode & Coefficient & $\Bref$ & Mode & Coefficient & $\Bref$\\
    \midrule
    $qe^-e^+$       & $C_{uB}$              & $6.6\times10^{-5}$ & $q\gamma\gamma$ & $C_{uB}$ & $3.7\times10^{-5}$\\
    $qe^-e^+$       & $C_{uW}$              & $1.5\times10^{-4}$ & $q\gamma g$     & $C_{uB}$ & $1.7\times10^{-3}$\\
    $qe^-e^+$       & $C_{\varphi Q}^{(1)},\,C_{\varphi u}$ & $6.3\times10^{-5}$ & $qgg$ & $C_{uG}$ & $1.1\times10^{-2}$\\
    $qe^-e^+$       & $C_{\ell Q}^{(1)11a3}$ & $2.4\times10^{-6}$ & $qZ\gamma$  & $C_{uW}$ & $1.5\times10^{-5}$\\
    $qe^-\mu^+$     & $C_{\ell Q}^{(1)12a3}$ (vector) & $2.4\times10^{-6}$ & $qZg$ & $C_{uW}$ & $6.6\times10^{-4}$\\
    $qe^-\mu^+$     & $C_{\ell equ}^{(1)12a3}$ (scalar) & $6.1\times10^{-7}$ & $qZg$ & $C_{\varphi Q}^{(1)}$ & $2.9\times10^{-4}$\\
    $qe^-\mu^+$     & $C_{\ell equ}^{(3)12a3}$ (tensor) & $2.9\times10^{-5}$ & $qW^+W^-$ & $C_{uW}$ & $4.9\times10^{-8}$\\
    $q\nu_e\bar\nu_e$ & $C_{uW}$            & $2.8\times10^{-4}$ & $qW^+W^-$ & $C_{u\varphi}$ & $4.0\times10^{-9}$\\
    \bottomrule
  \end{tabular}
\end{table}

A selection of three-body results is collected in table~\ref{tab:threebody}.
For the CLFV contact interactions, the massless widths follow a simple pattern,
$\Gamma_V=m_t^5/(1536\pi^3\Lambda^4)$, $\Gamma_S=\Gamma_V/4$ and
$\Gamma_T=12\,\Gamma_V$, so the tensor operator is by far the most efficient
source of $t\to qe\mu$. The two-boson rates follow the hierarchy one expects
from radiation off the two-body decays, with $qgg$ and $q\gamma g$ inheriting
the large chromodipole and electroweak-dipole rates, while $qW^+W^-$ is
suppressed by its tiny phase space to $\BR\lesssim10^{-7}$ even for unit
coefficients. A boosted top does not help here, since the invariant mass
available in the decay is fixed. Finally, the Higgs-pole contributions for
$C_{u\varphi}=1$ are $\Bref(t\to qh\to q\gamma\gamma)=1.3\times10^{-6}$,
$\Bref(t\to qh\to qZ\gamma)=8.2\times10^{-7}$ and
$\Bref(t\to qh\to qgg)=2.4\times10^{-5}$; the last value underestimates the
true rate by about a factor of two because it uses the leading-order
$h\to gg$ form factor.

\section{Rare-decay signals at linear colliders}
\label{sec:production}
Below the top-quark pair-production
threshold, only off-shell single top
and EFT-induced $e^+e^-\to t\bar q$ are available. The latter proceeds through
$s$-channel $\gamma^*/Z$ exchange with an FCNC $tq\gamma$ or $tqZ$ vertex, or
through an $e^+e^-tq$ contact interaction. It was searched for at LEP2~\cite{ALEPH:2002wad,OPAL:2001spi,L3:2002hbp,DELPHI:2003cln}
and has been studied at 240~GeV for future circular
colliders~\cite{Khanpour:2014xla,Shi:2019epw,Arroyo-Urena:2022oft,Sarkar:2026wma,Bar-Shalom:2026zqb}
and from 250~GeV upwards for linear colliders~\cite{Jueid:2024nbv}. Around 345--365~GeV the
threshold scan offers a sizeable but theoretically delicate sample. Between
380 and 550~GeV, one has a large continuum $t\bar t$ sample with well-separated
decay products, while at 1--3~TeV the pair cross section falls roughly as
$1/s$, the tops become boosted, and single-top and vector-boson-fusion
processes become relatively more important~\cite{CLICdp:2018esa}.
Above threshold, direct FCNC production, $e^+e^-\to t\bar q+\bar tq$, remains a
complementary probe of the same $tq\gamma$ and $tqZ$ couplings as the two-body
decays, and is particularly sensitive to four-fermion operators with
electrons~\cite{Durieux:2014xla,Shi:2019epw}; here I concentrate on rare
decays in SM $t\bar t$ events, where
one top (anti)quark undergoes an FCNC decay while the other
is tagged through $t\to bW \to b f_1 \bar f_2$.

For electron and positron beam polarisations $P_-$ and $P_+$, and neglecting the
electron mass, the Born cross section for $e^+e^-\to t\bar t$ is
\begin{equation}
  \sigma(P_-,P_+)=\tfrac14\left[(1-P_-)(1+P_+)\,\sigma_{LR}
  +(1+P_-)(1-P_+)\,\sigma_{RL}\right],
\end{equation}
where $\sigma_{LR}$ ($\sigma_{RL}$) is the cross section for fully polarised
$e^-_Le^+_R$ ($e^-_Re^+_L$) beams. Between 350~GeV and 3~TeV, $\sigma_{LR}$ is
larger than $\sigma_{RL}$ by a factor that falls from 2.5 to 2.2.
Table~\ref{tab:scenarios} combines
these cross sections with the luminosities and polarisation sharings of the current
linear-collider scenarios~\cite{LinearColliderVision:2025hlt}. The numbers are
at Born level, without initial-state radiation, beamstrahlung or QCD
corrections. These effects matter most at 3~TeV, where the full CLIC simulation
quotes about $3.1\times10^5$ pairs in $5\abinv$, compared with the Born estimate
of $1.1\times10^5$~\cite{CLICdp:2018esa}.

\begin{table}[t]
  \centering
  \caption{Operating scenarios used in this study, together with
    the polarisation-weighted Born cross section, the number of $t\bar t$ pairs
    and the selected signal for a rare branching fraction of $10^{-5}$ and a
    total efficiency of 20\%.}
  \label{tab:scenarios}
  \small
  \begin{tabular}{lccccrc}
    \toprule
    Scenario & $\sqrt{s}$ [GeV] & $L$ [ab$^{-1}$] & $|P_-|,|P_+|$ & $\bar\sigma$ [fb] & $N_{t\bar t}$ & $S$\\
    \midrule
    CLIC380  & 380  & 2.2 & 0.8, 0   & 584.7 & $1.29\times10^6$ & 5.1\\
    ILC500   & 500  & 4   & 0.8, 0.3 & 630.1 & $2.52\times10^6$ & 10.1\\
    LCF550   & 550  & 8   & 0.8, 0.6 & 621.5 & $4.97\times10^6$ & 19.9\\
    ILC1000  & 1000 & 8   & 0.8, 0.2 & 182.7 & $1.46\times10^6$ & 5.8\\
    CLIC1500 & 1500 & 4   & 0.8, 0   & 89.3  & $3.6\times10^5$  & 1.4\\
    CLIC3000 & 3000 & 5   & 0.8, 0   & 22.6  & $1.1\times10^5$  & 0.5\\
    \bottomrule
  \end{tabular}
\end{table}

The cross section peaks just above threshold and, as table~\ref{tab:scenarios}
shows, LCF550 collects about five million pairs thanks to its large luminosity
and positron polarisation, roughly four times the CLIC380 sample. The high-energy stages, despite their large luminosities,
provide fewer top quarks, and associated channels do not change this: the
28\,000 $t\bar t\nu_e\bar\nu_e$ events expected at 3~TeV would yield only
about 0.1 selected events for $\BR=10^{-5}$ and 20\% efficiency.

These samples can now be translated into rare-decay signals. In the narrow-width
approximation, the selected signal in channel $i$ is
\begin{equation}
  S_i=2N_{t\bar t}\,\BR_i\,\BR(t\to bW)\,f_{\rm tag}\,f_{{\rm daughter},i}\,
  \epsilon_{{\rm rec},i},
  \label{eq:yield}
\end{equation}
where the factor two accounts for either top decaying rarely, $f$ denotes the
branching fractions of the selected tag-side and rare-side daughters, and
$\epsilon_{\rm rec}$ is the reconstruction efficiency. There is no further
factor of two from summing over $q=u,c$ unless both coefficients are present.
To quantify the visibility I use the Asimov median discovery significance for
a counting experiment~\cite{Cowan}:
\begin{equation}
Z_A=\sqrt{2[(S+B)\ln(1+S/B)-S]},
\end{equation}
where $S$ and $B$ are the expected numbers of signal and background events. This expression is
modified to take into account a $\delta_B=10\%$ uncertainty on the background normalisation. For large
backgrounds, this behaves as $Z\simeq S/\sqrt{B+(\delta_BB)^2}$ and saturates,
while for very small backgrounds, the low-count regime has to be treated with
exact Poisson statistics.

\begin{figure}[t]
  \centering
  \sidecaption
  \includegraphics[width=0.5\textwidth]{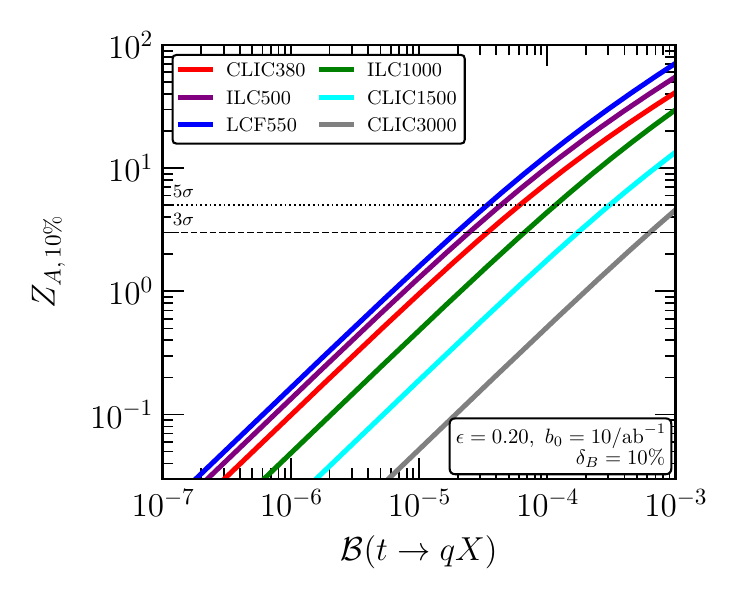}
  \caption{Median discovery significance as a function of the rare branching
    fraction for a common efficiency $\epsilon=0.2$, a selected background of
    $b_0=10$ events per ab$^{-1}$ and a 10\% background uncertainty. The
    horizontal lines indicate $3\sigma$ and $5\sigma$. The differences between the
    curves reflect only the top-pair samples of table~\ref{tab:scenarios}.}
  \label{fig:visibility}
\end{figure}

To isolate the effect of the top-pair sample, fig.~\ref{fig:visibility}
assumes the same efficiency, $\epsilon=0.2$, and the same selected background
rate, $b_0=10$ events per ab$^{-1}$, at every energy. A $5\sigma$ excess then
requires $\BR=6.1\times10^{-5}$ at CLIC380, $4.3\times10^{-5}$ at ILC500 and
$3.4\times10^{-5}$ at LCF550, but $1.2\times10^{-4}$, $3.1\times10^{-4}$ and
$1.1\times10^{-3}$ at the 1, 1.5 and 3~TeV stages. In the
statistics-dominated regime, the branching-fraction reach improves as
$L^{-1/2}$, and the reach on a single coefficient only as $L^{-1/4}$. For a
background-free search, the scalings become $L^{-1}$ and $L^{-1/2}$, which is
why background rejection matters at least as much as luminosity. A
branching-fraction reach translates into a coefficient reach through
$|C_i/\Lambda^2|=\sqrt{\BR_{i}/\Brefi}\ \mathrm{TeV}^{-2}$.

\begin{table}[t]
  \centering
  \caption{Illustrative signal yields and significances (including a 10\%
    background uncertainty) at CLIC380 and LCF550 for a single coefficient
    $C_i=0.1$ at $\Lambda=1$~TeV. Efficiencies and background rates $b_0$ are
    assumed, not simulated; they include the tag-side and rare-side daughter
    branching fractions, and $b_0$ is the selected background per ab$^{-1}$.}
  \label{tab:channels}
  \small
  \begin{tabular}{llcccrcrc}
    \toprule
    Mode & Coefficient & $\BR$ & $\epsilon$ & $b_0$ & $S_{380}$ & $Z_{380}$ & $S_{550}$ & $Z_{550}$\\
    \midrule
    $q\gamma$      & $C_{uB}$               & $7.3\times10^{-5}$ & 0.20  & 91   & 37.5 & 1.49 & 145.0 & 1.85\\
    $qg$           & $C_{uG}$               & $1.3\times10^{-4}$ & 0.10  & 3000 & 32.2 & 0.05 & 124.4 & 0.05\\
    $qgg$          & $C_{uG}$               & $1.1\times10^{-4}$ & 0.05  & 3000 & 13.5 & 0.02 & 52.2  & 0.02\\
    $q\gamma g$    & $C_{uB}$               & $1.7\times10^{-5}$ & 0.10  & 300  & 4.4  & 0.06 & 17.1  & 0.07\\
    $qZ\to q\ell\ell$ & $C_{\varphi Q}^{(1)}$ & $1.9\times10^{-5}$ & 0.013 & 30   & 0.66 & 0.06 & 2.5   & 0.09\\
    $qe^-\mu^+$    & $C_{\ell equ}^{(3)}$   & $2.9\times10^{-7}$ & 0.20  & 1    & 0.15 & 0.10 & 0.58  & 0.19\\
    $qW^+W^-$      & $C_{uW}$               & $4.9\times10^{-10}$& 0.045 & 30   & $<0.01$ & $<0.01$ & $<0.01$ & $<0.01$\\
    \bottomrule
  \end{tabular}
\end{table}

Table~\ref{tab:channels} goes one step further and assigns channel-specific
efficiencies and background rates for a common coefficient $C_i=0.1$. These
inputs are educated guesses and not the result of a detector simulation, but
they make the different regimes visible. The hadronic channels $qg$, $qgg$ and
$q\gamma g$ have sizeable yields and yet very low significances, because the
assumed multijet and $W^+W^-$+jets backgrounds of several hundred to a few thousand
events per ab$^{-1}$ swamp them. The CLFV channel $qe\mu$ is the opposite case:
its background is very small, but the rate at this coefficient is too low.
The photon mode is the best compromise, with $Z\approx1.5$--1.8, and remains
below $3\sigma$ at $C_{uB}=0.1$.

As a reality check, the CLIC detector-level study of $t\to c\gamma$ at
380~GeV~\cite{CLICdp:2018esa} selects 340 signal events for $\BR=10^{-3}$ and
$1\abinv$ over 91 background events, and obtains an expected 95\% confidence-level limit
$\BR(t\to c\gamma)<2.6\times10^{-5}$ from a fit to the output of a boosted decision tree.
Rescaling this selection to $2.2\abinv$ gives $S=19.4$ over $B=200$ at
$\BR=2.6\times10^{-5}$, i.e.\ $Z=1.35$ (0.78 with a 10\% background
uncertainty), and $Z=5$ at $\BR=10^{-4}$. A single-bin discovery
significance below $2\sigma$ at the branching fraction of a shape-based
exclusion limit is consistent, and the comparison shows that the efficiency
and background assumed above for the photon channel are of the right order.
The CLIC study assumes unpolarised beams and a fully hadronic spectator top,
so beam polarisation and semileptonic tags leave room for improvement.

\section{Summary and outlook}
\label{sec:summary}
Rare top decays remain one of the promising directions in the search
for new physics beyond the SM. Describing them in a general-flavour SM effective field theory has the
practical advantage that the two-body modes, the semileptonic decays
and the final states with two gauge bosons are all controlled by the same
Wilson coefficients. Electroweak symmetry then ties $t\to q\gamma$ to
$t\to qZ$, $t\to q\nu\bar\nu$ to $t\to q\ell^+\ell^-$, and $t\to qg$ to
$t\to qgg$, among others, and these correlations should be part of any interpretation. In
this contribution, I have discussed a selection
of rare top-quark decays induced by dimension-six operators and their
prospects at future linear colliders.

Assuming a baseline signal efficiency of 20\% and a selected background of 10 events per ab$^{-1}$,
the 380--550~GeV stages of a linear collider can reach branching fractions of
$3$--$6\times10^{-5}$ at $5\sigma$, while the TeV stages are limited to
$10^{-4}$--$10^{-3}$ because of the smaller top-pair samples. The most promising channels for a dedicated analysis are
$t\to q\gamma$, the CLFV mode $t\to qe\mu$ and a resolved $q\gamma\gamma$ category, with $t\to qZ$ and $t\to qh$ adding
correlated information on the same operators. Hadronic modes need excellent flavour tagging and careful modelling of multijet backgrounds before their large rates translate into
sensitivity. The next steps are to include beam spectra and initial-state radiation, to replace the assumed
efficiencies and backgrounds by a full simulation with a detector model, and to combine the channels
in a multi-coefficient fit with a consistent treatment of the top width. All these
ingredients are left for a future study.

\section*{Acknowledgements}
The author thanks the organisers of LCWS2026 for the invitation to present this work.
The author is supported by a Korea Institute for Advanced Study (KIAS) grant
funded by the Korean government. The Feynman diagrams in this
article were drawn with \textsf{TikZ-Feynman}~\cite{Ellis:2016jkw}.

\bibliography{references}

\end{document}